\documentclass[conference]{IEEEtran}
\IEEEoverridecommandlockouts

\usepackage{amsmath,amssymb,amsfonts}
\usepackage{algorithmic}
\usepackage{graphicx}
\usepackage{textcomp}
\usepackage{cleveref}
\usepackage{xcolor}
\def\BibTeX{{\rm B\kern-.05em{\sc i\kern-.025em b}\kern-.08em
    T\kern-.1667em\lower.7ex\hbox{E}\kern-.125emX}}
\usepackage{tikz}
\usepackage[
sorting=none
]{biblatex}
\def\BibTeX{{\rm B\kern-.05em{\sc i\kern-.025em b}\kern-.08em
    T\kern-.1667em\lower.7ex\hbox{E}\kern-.125emX}}
\newcommand\copyrighttext{%
  \footnotesize © 2025 IEEE. Personal use of this material is permitted. Permission from IEEE must be obtained for all other uses, in any current or future media, including reprinting/republishing this material for advertising or promotional purposes, creating new collective works, for resale or redistribution to servers or lists, or reuse of any copyrighted component of this work in other works.}
\newcommand\copyrightnotice{%
\begin{tikzpicture}[remember picture,overlay]
  \node[anchor=south,yshift=10pt] at (current page.south) {\fbox{\parbox{\dimexpr\textwidth-\fboxsep-\fboxrule\relax}{\copyrighttext}}};
\end{tikzpicture}%
}
\begin{document}

\title{Android Automotive for Software-Defined Vehicles: An Assessment of Capabilities, Limitations, And Future Directions}

\author{\IEEEauthorblockN{1\textsuperscript{st} Johannes Stümpfle}
\IEEEauthorblockA{\textit{Institute of Industrial Automation and Software Engineering} \\
\textit{University of Stuttgart}\\
Stuttgart, Germany \\
johannes.stuempfle@ias.uni-stuttgart.de}
\and
\IEEEauthorblockN{2\textsuperscript{nd} Akshay Kumar Venkatesha Narla}
\IEEEauthorblockA{\textit{Institute of Industrial Automation and Software Engineering} \\
\textit{University of Stuttgart}\\
Stuttgart, Germany \\
akshay.narla@ias.uni-stuttgart.de}
\and
\IEEEauthorblockN{3\textsuperscript{rd} Nasser Jazdi}
\IEEEauthorblockA{\textit{Institute of Industrial Automation and Software Engineering} \\
\textit{University of Stuttgart}\\
Stuttgart, Germany \\
nasser.jazdi@ias.uni-stuttgart.de}
\and
\IEEEauthorblockN{4\textsuperscript{th} Michael Weyrich}
\IEEEauthorblockA{\textit{Institute of Industrial Automation and Software Engineering} \\
\textit{University of Stuttgart}\\
Stuttgart, Germany \\
michael.weyrich@ias.uni-stuttgart.de}
}
\maketitle
\copyrightnotice
\begin{abstract}
The automotive industry is rapidly shifting towards software-defined vehicles (SDVs), with automotive operating systems becoming central to system integration. Android Automotive Operating System (AAOS) has gained significant adoption from manufacturers due to its developer ecosystem, Over-the-Air capabilities, and Hardware Abstraction Layer that decouples software from hardware. Despite its growing industry presence, a gap exists in academic research examining AAOS's role in the SDV transformation. This paper provides a technical assessment of AAOS through code analysis, architecture review, and implementation on an intelligent cockpit platform. We examine AAOS's potential beyond infotainment to more integral roles in automotive architecture, identifying both strengths—software flexibility, scalability, and cloud integration—and limitations—real-time performance constraints, Google ecosystem dependency, and safety-critical function capabilities. Our contributions include a systematic architecture review focused on HAL implementation, identification of technical limitations for broader automotive applications, documentation of implementation challenges through our case study, and extended architecture components addressing identified limitations. This research informs both academic discourse and industry practice regarding AAOS's role in the evolution towards fully software-defined vehicles.
\end{abstract}


\section{Introduction}
The automotive industry is undergoing a transformative shift toward software-defined vehicles (SDVs), where software rather than hardware increasingly drives innovation, functionality, and user experience \cite{jiang2024vehicle}. This paradigm shift represents one of the most significant disruptions in automotive design since the introduction of electronic control units. Central to this transformation is the emergence of comprehensive automotive operating systems that serve as the foundation for integrating vehicle functions, connectivity services, and user interfaces \cite{blanco2023comprehensive}.
Among these emerging platforms, Android Automotive OS (AAOS) has gained substantial industry adoption from manufacturers including Volvo, Polestar, Renault and Ford (Lincoln) \cite{noauthor_state_nodate}. Unlike Android Auto, which simply mirrors smartphone content, AAOS runs natively in vehicles, enabling deeper integration with vehicle systems through its Hardware Abstraction Layer (HAL) \cite{noauthor_what_nodate}. This architectural approach potentially enables greater standardization across diverse vehicle architectures while reducing development costs and accelerating innovation.

Despite AAOS's growing industry presence, there remains a notable gap in academic research examining its technical capabilities, limitations, and potential role in facilitating the broader SDV transformation. This gap is particularly significant as the automotive industry actively debates which software architectures will best support future mobility innovations.
This paper addresses this research gap through a comprehensive technical assessment of AAOS in the context of software-defined vehicles. We examine its architecture, implementation challenges, and potential for extension beyond its current capabilities. Our research combines systematic code analysis, architecture review, and a practical case study implementing AAOS on an NXP chipset for intelligent cockpit applications. We provide insights into both the current capabilities and limitations of AAOS for supporting the broader requirements of software-defined vehicles.
The key contributions of this paper include: (1) a systematic review of AAOS architecture with particular focus on its HAL implementation and integration capabilities; (2) identification of technical limitations for broader automotive applications, particularly regarding real-time processing and safety-critical functions; (3) documentation of implementation challenges through a case study on an intelligent cockpit platform; and (4) conception and implementation of extended architecture components that address identified limitations for vendor-agnostic functions beyond standard AAOS capabilities. By providing this comprehensive assessment, we aim to inform both academic discourse and industry practice regarding the role of AAOS in the evolution toward fully software-defined vehicles.

The paper is structured as follows: We begin by presenting our research methodology in \Cref{sec:methodology}. \Cref{sec:background} provides a detailed architecture analysis of AAOS and a literature review of SDV research. We then present our case study in \Cref{sec:case-study} implementing AAOS on an intelligent cockpit platform. The discussion in \Cref{sec:discussion} synthesizes our findings regarding AAOS capabilities and limitations for SDV applications, while \Cref{sec:conclusion} concludes our paper.

\section{Research Methodology} \label{sec:methodology}
This study employs a multi-faceted research methodology to comprehensively assess AAOS in the context of software-defined vehicles. Our objective is to develop a holistic understanding of AAOS's capabilities, limitations, and potential future directions by combining theoretical analysis with practical implementation. The research methodology consists of three complementary approaches: literature review, technical architecture analysis, and a hands-on case study.
First, we conduct a literature review focusing specifically on research that addresses AAOS in the context of software-defined vehicles. This review aims to establish the current state of academic knowledge regarding AAOS, identify existing research gaps, and position our study within the broader SDV research landscape.
Second, we perform a systematic code and architecture analysis of AAOS to develop a deeper technical understanding of its design principles, components, and integration capabilities. This analysis involves examining the AAOS codebase, with particular focus on the HAL, system services, security mechanisms, and integration interfaces. Through this technical analysis, we identify the architectural boundaries of AAOS, its integration points with vehicle systems, and potential limitations for broader automotive applications beyond infotainment.
Third, we conduct a comprehensive case study implementing AAOS on an intelligent cockpit platform using an NXP chipset. Our implementation specifically explores extending the HAL to incorporate additional sensor inputs and actuator control beyond those natively supported. This hands-on approach allows us to encounter and document practical challenges in extending AAOS beyond its intended use cases.
The findings from these three methodological components are synthesized in our discussion section, where we evaluate AAOS's suitability for broader automotive applications, identify key technical and strategic challenges, and propose potential future directions for both the platform itself and its implementation in software-defined vehicles.

\section{Background} \label{sec:background}
In this section we give an outlook on the current status of AAOS on both the technological side as well as the current state of art regarding research on AAOS.
\subsection{Android Automotive OS: Architecture Analysis}
\begin{figure}
    \centering
    \includegraphics[width=\linewidth]{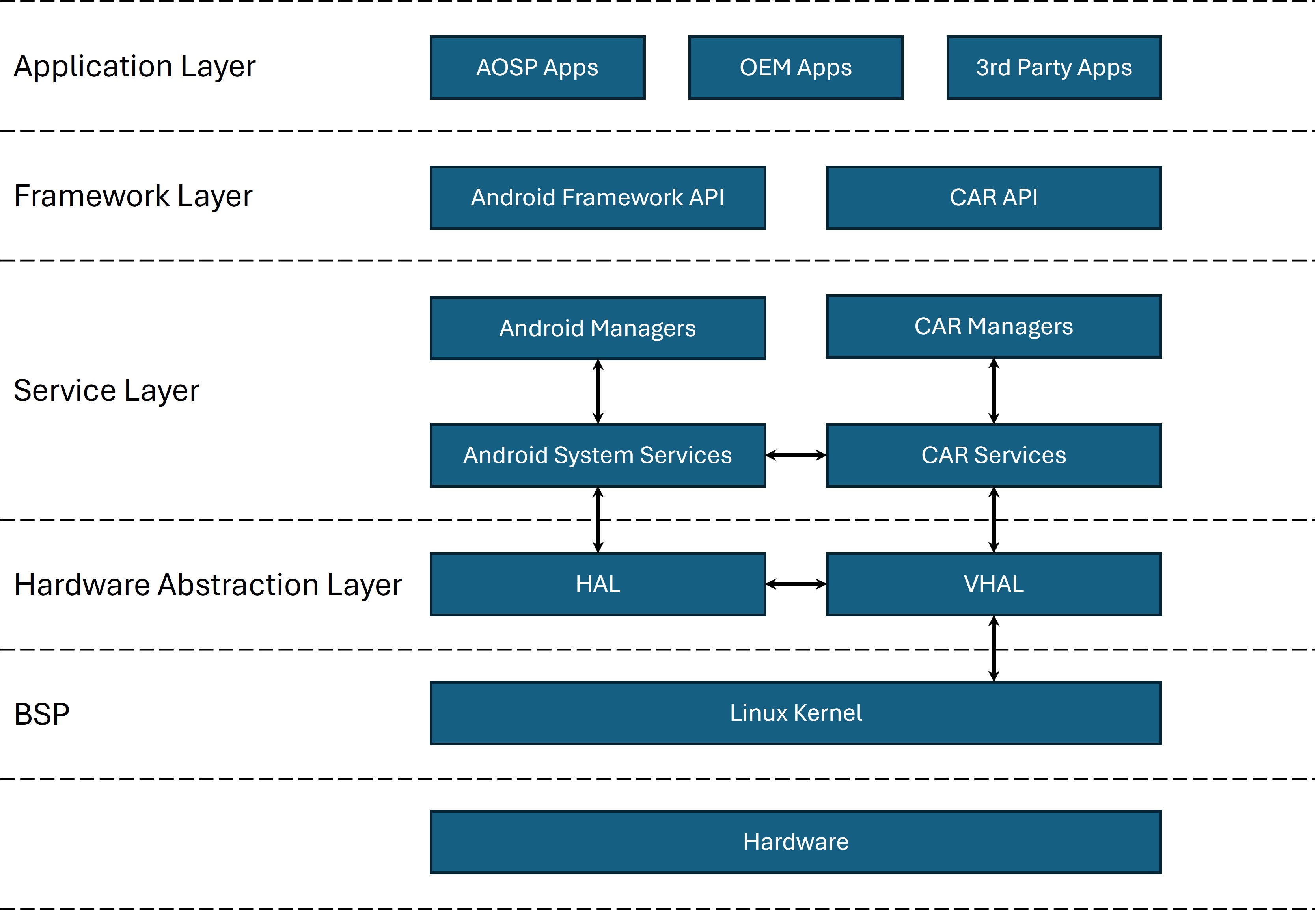}
    \caption{The Android Automotive OS architecture.}
    \label{fig:architecture-label}
\end{figure}

AAOS is a fully embedded infotainment platform developed by Google, designed to run natively on a vehicle's hardware \cite{noauthor_design_nodate}. Built on the Android Open Source Project (AOSP), it integrates with in-vehicle networks such as the Controller Area Network (CAN) bus to interact directly with Electronic Control Units (ECUs). This native integration enables AAOS to access core vehicle functions while remaining vehicle-agnostic and customizable by OEMs. The architecture consists of the application framework, system services, HAL, and Linux kernel, facilitating modular development and efficient hardware communication as seen in \Cref{fig:architecture-label}.

\subsubsection{API Framework and Application Integration}
AAOS provides high-level APIs through the \textit{android.car} package and its sub-packages, allowing developers to access vehicle data without direct hardware interaction. Core components include manager classes such as \textit{CarPropertyManager}, \textit{CarPowerManager}, and \textit{CarSensorManager}, which mediate between vehicle systems and applications. Navigation apps can access real-time speed or location data, while other apps may adjust climate settings or monitor battery status. These APIs operate through the service layer using Android's Binder IPC mechanism, ensuring secure, controlled access to sensitive system functions. While standard APIs cover a wide range of use cases, their modular structure also allows extensions to accommodate proprietary functions or OEM-specific features.
\subsubsection{Hardware Abstraction Layer and VHAL Customization}
The Hardware Abstraction Layer in AAOS, and specifically the Vehicle HAL (VHAL), plays a critical role in bridging software and vehicle hardware. It defines a standardized interface for accessing and managing vehicle properties across different hardware platforms. Each property—whether standard or vendor-defined—is described using the \textit{VehiclePropConfig} structure, which includes metadata such as access mode, change frequency (static, on-change, or continuous), and vehicle area. Properties can represent primitive types, vectors, or mixed-type structures, enabling flexible data handling. For OEMs with custom hardware, the VHAL supports vendor-specific properties, assigned unique IDs and optional access restrictions. These are typically accessed via \textit{CarPropertyManager} for Java-based apps or through native libraries like \textit{libvhalclient}, ensuring compatibility with both app-level and low-level implementations. This abstraction layer enables AAOS to function consistently across vehicle models and supports customized feature development without sacrificing platform stability.
\subsubsection{Communication Protocol Integration and Extended Middleware}
To interact with ECUs and other vehicle systems, AAOS leverages automotive communication protocols, primarily CAN and LIN. CAN is a high-speed, priority-based protocol used for critical tasks like engine management and diagnostics, while LIN is a simpler, time-triggered protocol suited for non-critical features such as window control or seat adjustment. These signals are interpreted and standardized by the VHAL, which abstracts raw messages into readable property formats like \textit{PERF\_VEHICLE\_SPEED}. This abstraction allows developers to access real-time hardware data without dealing with protocol-specific complexity.
However, AAOS does not natively support direct access to lower-level protocols such as CAN. To bridge this gap, middleware solutions—like the Embedded Android SDK Extension by Kynetics—can be used. These provide bindings between native protocol libraries and the Android runtime, enabling developers to interact with CAN directly from Android apps using familiar languages like Kotlin or Java. This expands the system's flexibility and opens up new possibilities for custom feature integration, especially in hardware-heavy applications.

\subsection{Literature Review}
Android Automotive OS is examined as an operating system for vehicles in a variety of contexts. Several studies apply it to in-vehicle infotainment systems, while others explore its adaptation for electric vehicle interfaces, advanced driver assistance platforms, or motor control. Macario et al. \cite{Macario2009in} were among the first to address an infotainment architecture based on Android in the literature. Also, Pesé et al. \cite{Pese2020Security} present a system architecture and proof‐of-concept design for infotainment systems, whereas Osswald and Lienkamp \cite{Osswald2014Automotive} design a Human-Machine Interface for electric vehicles. Ramadini et al. \cite{Ramadini2024Setting} demonstrate its use in powertrain monitoring, and Usorac and Pavković \cite{Usorac2021Linux} propose a Linux container solution to integrate Android applications onto automotive-grade platforms.

Key themes emerge:
\begin{itemize}
    \item \textit{Security and privacy:} Eriksson et al. \cite{Eriksson2019On} and Pesé \cite{Pese2020Security} highlight third-party app vulnerabilities and permission issues, and Gözübüyük et al. \cite{Gozubuyuk2024Analyzing} document high-frequency data collection (e.g., 25 Hz speed data) along with privacy policy gaps. Further, Moiz et al. \cite{moiz2022survey} survey current security vulnerabilities in their research. Moreover, Babu et al. \cite{babu2021android} explore the testing of AAOS systems on the example of a rear seat entertainment system.
    \item \textit{System architecture and customization:} A range of approaches is evident—from automotive-oriented extensions of Google Android to OEM-specific implementations that balance third-party developer access with system integrity.
    \item \textit{Integration challenges:} Studies report diverse methods to access Electronic Control Units, in-vehicle networks, and sensor data, all while managing security, compatibility, and performance concerns.
\end{itemize}

Despite these valuable contributions, the literature lacks comprehensive technical assessments of AAOS's capabilities and limitations specifically in the context of software-defined vehicles. Most existing studies focus on isolated use cases or specific technical aspects rather than evaluating AAOS as a potential platform for broader automotive applications. This research gap is particularly significant as the industry moves toward more integrated software architectures where operating systems must support not only infotainment but also safety-critical functions and advanced automation features. Our work aims to address this gap by providing a holistic technical evaluation based on both architectural analysis and practical implementation experience.

\section{Case Study: AAOS On The Intelligent Cockpit} \label{sec:case-study}
Our case study focuses on developing functionality that crosses traditional infotainment boundaries to test AAOS's extensibility for broader automotive applications. Rather than implementing typical infotainment features, we designed a use case that bridges infotainment, body functions, and advanced driver assistance domains—areas traditionally separated in automotive architecture.

The selected use case implements an automatic door control system based on camera-based passenger recognition. When an authorized user approaches the vehicle, the system:

\begin{enumerate}
    \item Captures video input from the vehicle's external camera
    \item Processes this input using computer vision models to identify authorized users
    \item Upon positive identification, automatically triggers the door unlock and open mechanisms
\end{enumerate}

This function represents a "comfort feature" that falls outside traditional infotainment boundaries while remaining a plausible feature for future vehicles. Its research value lies in requiring integration of multiple subsystems: camera input (AAOS APIs), machine learning processing (beyond standard infotainment processors), and door control mechanisms (traditionally managed by body control ECUs inaccessible to infotainment systems).

The challenge with implementing this functionality through AAOS lies in the platform's architectural boundaries. While AAOS provides APIs for accessing camera inputs, it doesn't natively support direct communication with body control ECUs or execution of computationally intensive machine learning models—reflecting AAOS's primary focus on infotainment rather than vehicle control systems. 

In the following we first outline the conception of the selected use case and then showcase the setup and implementation on a physical cockpit demonstrator.

\subsection{Conception}
\begin{figure}[bt]
    \centering
    \includegraphics[width=\linewidth]{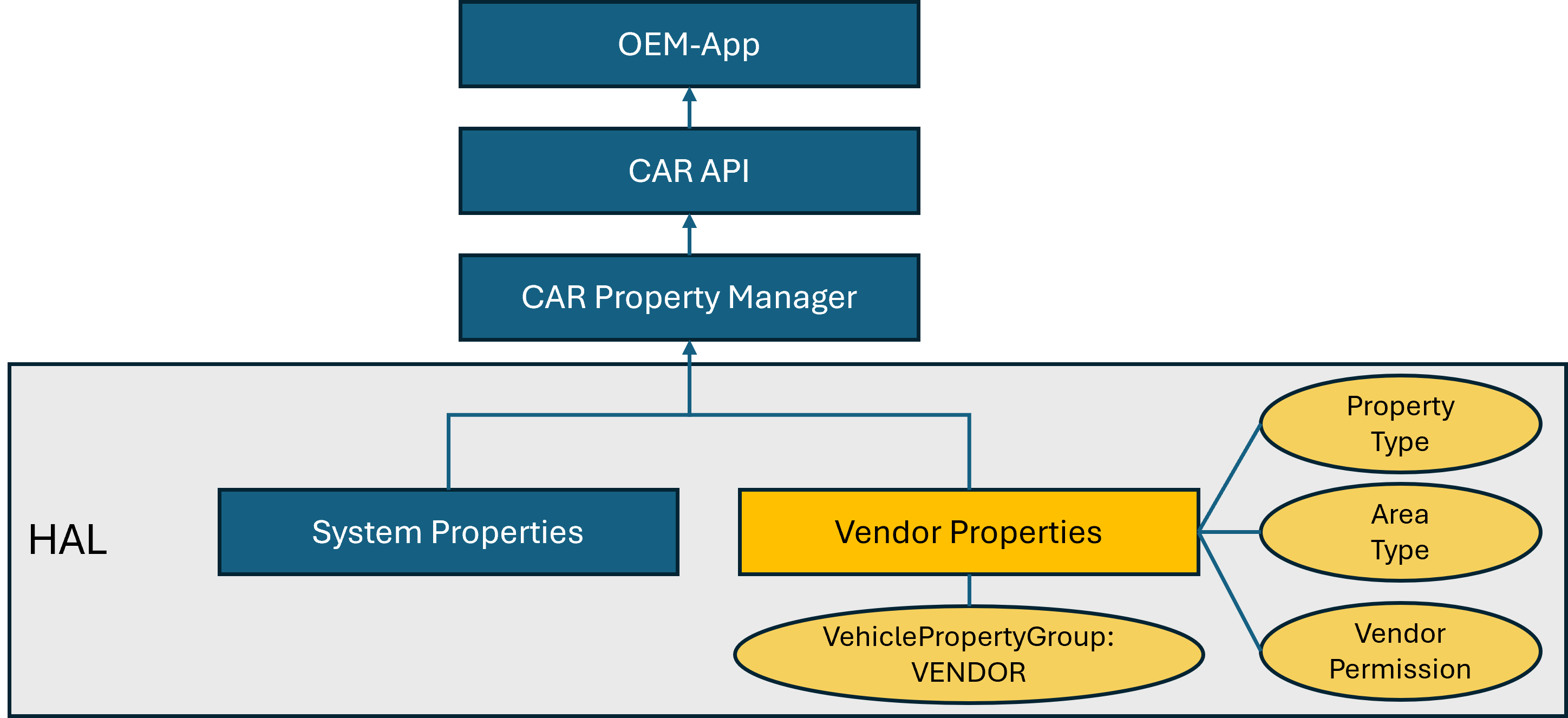}
    \caption{Excerpt of the conception showcasing the use of system and vendor properties.}
    \label{fig:concept}
\end{figure}

To enable our use case, we developed an architectural framework extending AAOS capabilities while maintaining system stability. The core concept decouples feature logic from execution logic, creating a flexible infrastructure accommodating both standard AAOS functionality and custom extensions without major modifications.
The architectural design follows a modular approach with separation of concerns, allowing new features without modifying the underlying framework—crucial in automotive systems where reliability is paramount. The architecture introduces a centralized controller managing interactions between modules and coordinating data flow.
Our framework addresses a fundamental AAOS limitation: while it supports standardized vehicle properties through the Car API, it lacks native support for OEM-specific features like our door control system. To overcome this, we leveraged two property types, shown in \Cref{fig:concept}:

\begin{enumerate}
    \item System properties: Standard properties accessible through the Car API (camera feeds)
    \item Vendor properties: Custom-defined properties extending the VHAL to enable communication with additional vehicle systems (door control ECU)
\end{enumerate}

Vendor properties were critical, enabling communication between AAOS and door control ECUs. Implementation required defining unique VehiclePropertyIDs, metadata, permission structures, and registering them within VHAL before rebuilding the system image—providing a standardized method for extending AAOS functionality while maintaining architectural integrity.

The framework consists of two primary components:

\begin{itemize}
    \item Workflow Management
    \begin{itemize}
        \item IntegrationClass: Central controller initializing modules, registering them with unique identifiers, and managing execution flow between components
        \item OutputObject: Standardized data structure for information exchange between modules
    \end{itemize}

    \item Functional Modules
    \begin{itemize}
        \item Features implemented as distinct classes inheriting from a BaseModule abstract class
        \item This approach allows independent development, testing, and deployment
    \end{itemize}
\end{itemize}

We exposed this functionality as a system-level service using Android Interface Definition Language (AIDL), enabling Inter-Process Communication between client applications and our service with multi-threading support—transforming our extension into a platform-level capability available to any application with appropriate permissions.

\subsection{Implementation}
\begin{figure}[b]
    \centering
    \includegraphics[width=\linewidth]{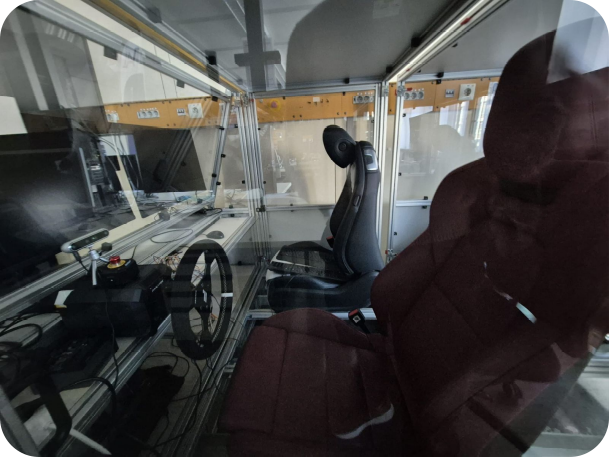}
    \caption{Setup of our intelligent cockpit.}
    \label{fig:setup}
\end{figure}

Our case study uses our intelligent mock cockpit installation designed to replicate a complete vehicle environment as shown in \Cref{fig:setup}. This includes a full-scale rig with functional doors, sensors, actuators, and multiple ECUs—providing an ideal platform for testing AAOS implementations in a controlled yet realistic automotive environment.
The central component is an NXP i.MX 8QXP processor board, an automotive-grade SoC with built-in AAOS support. This processor was selected for its compatibility with AAOS and capabilities for handling infotainment workloads while meeting automotive reliability requirements, featuring heterogeneous processing cores, hardware video acceleration, and virtualization support.
For the user interface, we integrated a touchscreen display in the central console area. The mock cockpit includes dedicated ECUs for controlling door mechanisms and seat adjustments communicating over a CAN bus, replicating typical in-vehicle network architecture. Additionally, our setup incorporates an NVIDIA Jetson module for machine learning acceleration, crucial for running the computationally intensive computer vision models required for our driver identification system.

\section{Discussion} \label{sec:discussion}
By triangulating insights from our literature review, architecture analysis, and case study implementation, we have developed a comprehensive understanding of AAOS's current capabilities and limitations in the context of software-defined vehicles.

\textbf{AAOS Beyond Infotainment: Opportunities and Challenges:} Our findings indicate that while AAOS was primarily designed as an infotainment platform, it possesses significant extensibility potential for broader vehicular applications. The architecture analysis revealed a well-structured system with clear separation between application layers and hardware interfaces through the VHAL. This modular design creates opportunities for extending functionality beyond traditional infotainment boundaries.
The case study demonstrated that AAOS can indeed be extended to integrate with critical vehicle systems such as door control mechanisms and advanced AI-based recognition systems. However, this extension required significant customization through vendor properties and custom middleware. This highlights a fundamental tension: AAOS offers extensibility, but within architectural constraints that prioritize system stability and security over unlimited access to vehicle hardware.
This observation aligns with findings from our literature review, where multiple studies documented diverse approaches to AAOS customization and integration, ranging from containerized solutions to extensive VHAL modifications. The literature particularly emphasized security concerns when extending AAOS functionality, a consideration that was central to our own architectural decisions.

\textbf{Cross-Domain Integration Challenges:} Our case study implementation of user recognition with automatic door control deliberately crossed traditional automotive domains (infotainment, body control, and driver assistance). This cross-domain approach revealed several key challenges:

\begin{enumerate}
    \item Hardware Heterogeneity: The need to integrate the NXP infotainment processor with both conventional ECUs and the NVIDIA Jetson AI module demonstrated the complexity of managing heterogeneous computing architectures. Current AAOS implementations lack standardized frameworks for coordinating computational tasks across diverse hardware platforms.
    \item Architectural Boundaries: While AAOS provides standardized APIs for accessing camera inputs and other infotainment functions, it does not natively support direct communication with body control ECUs. Our implementation required custom vendor properties and extensions to bridge these architectural boundaries.
    \item System Security vs. Accessibility: Creating secure communication channels between AAOS and vehicle control systems introduced significant complexity. The platform's security architecture, while robust, creates deliberate boundaries that must be carefully navigated when implementing cross-domain functionality.
\end{enumerate}

These challenges suggest that while AAOS can be extended beyond infotainment, significant engineering effort is required to facilitate seamless cross-domain integration. This aligns with observations in the literature regarding the fragmented nature of automotive software architecture and the challenges of implementing truly integrated software-defined vehicles.

\textbf{AAOS in the Evolution of Software-Defined Vehicles:} Our research positions AAOS at an interesting inflection point in the evolution of automotive software platforms. The system represents a significant advancement over traditional infotainment systems, offering a standardized, extensible platform built on modern software principles. However, it still reflects the domain-specific architectural approach that has dominated automotive software development.
True software-defined vehicles will likely require more holistic platforms that transcend traditional domain boundaries. Our case study suggests that while AAOS can be extended toward this vision, its fundamental architecture still reflects its infotainment-centric origins. The effort required to implement cross-domain functionality suggests that AAOS in its current form may be better positioned as a component within a broader software architecture rather than as the central platform for fully software-defined vehicles.
Nevertheless, AAOS introduces valuable software engineering practices to the automotive domain, including standardized APIs, modular architecture, and extensive abstraction layers. These principles could inform the development of more integrated platforms in the future, potentially building on AAOS's strengths while addressing its limitations in cross-domain integration.

\textbf{Implications for OEMs and Developers:}
For automotive OEMs considering AAOS adoption, our research offers several practical insights:

\begin{enumerate}
    \item Customization Strategy: OEMs should develop a clear strategy for AAOS customization that balances platform stability with feature differentiation. Our architectural framework, which decouples feature logic from execution logic, offers one approach to extending AAOS while maintaining system integrity.
    \item Integration Planning: Implementing cross-domain features requires careful planning of integration points between AAOS and existing vehicle systems. The VHAL provides a standardized extension mechanism, but requires significant engineering effort to implement effectively.
    \item Development Ecosystem: The modular nature of AAOS enables independent development of features, potentially accelerating innovation cycles. However, OEMs must establish governance frameworks to maintain system coherence across independently developed components.
\end{enumerate}

For developers working with AAOS, our case study highlights the importance of understanding both the platform's capabilities and its architectural boundaries. The system's extensibility can be leveraged for innovative features, but requires thoughtful design that respects the platform's security model and abstraction layers.

\textbf{Future Research Directions:}
Our research identifies several promising directions for future work on AAOS and automotive software platforms more broadly:

\begin{enumerate}
    \item Standardized Cross-Domain Frameworks: Developing standardized frameworks for cross-domain integration could reduce the engineering effort required to implement features that span traditional automotive domains.
    \item Security Models for Extended Functionality: Further research is needed on security models that balance platform protection with the flexibility required for innovative features that access multiple vehicle systems.
    \item Heterogeneous Computing Architectures: The integration of specialized processors for AI and other computationally intensive tasks suggests the need for more sophisticated approaches to distributing computational workloads across automotive hardware platforms.
    \item Migration Paths to Fully Integrated Architectures: Research on transition strategies from domain-specific architectures to more holistic software platforms could provide valuable guidance for OEMs navigating the evolution toward software-defined vehicles.
\end{enumerate}

\section{Conclusion} \label{sec:conclusion}
Our triangulated research approach has provided a multidimensional understanding of AAOS's capabilities and limitations. The platform offers significant potential for extending vehicle functionality beyond traditional infotainment boundaries, but still reflects architectural constraints that create challenges for cross-domain integration.
As the automotive industry continues its evolution toward software-defined vehicles, AAOS represents an important step in introducing modern software engineering practices to the domain. However, realizing the full vision of software-defined vehicles will likely require architectural approaches that more fundamentally transcend traditional domain boundaries.
By documenting both the opportunities and challenges associated with AAOS implementation, this research contributes to the academic understanding of automotive operating systems while offering practical insights for industry practitioners navigating the complex landscape of automotive software platforms.

\section*{Acknowledgment}

The authors would like to thank the German Federal Ministry of Education and Research (BMBF) (under Grant Number: 16MEE0472) and the Chips Joint Undertaking for the financial support under Grant Agreement No: 101139789 (HAL4SDV). The responsibility for the content of this publication lies with the authors.

\printbibliography

\end{document}